\PassOptionsToPackage{unicode}{hyperref}
\PassOptionsToPackage{hyphens}{url}
\PassOptionsToPackage{dvipsnames,svgnames,x11names}{xcolor}
\documentclass[
  english,
  10pt,
]{article}
\usepackage{xcolor}
\usepackage[margin=1in]{geometry}
\usepackage{amsmath,amssymb}
\usepackage{iftex}
\ifPDFTeX
  \usepackage[T1]{fontenc}
  \usepackage[utf8]{inputenc}
  \usepackage{textcomp} 
\else 
  \usepackage{unicode-math} 
  \defaultfontfeatures{Scale=MatchLowercase}
  \defaultfontfeatures[\rmfamily]{Ligatures=TeX,Scale=1}
\fi
\usepackage{lmodern}
\ifPDFTeX\else
\fi
\IfFileExists{upquote.sty}{\usepackage{upquote}}{}
\IfFileExists{microtype.sty}{
  \usepackage[]{microtype}
  \UseMicrotypeSet[protrusion]{basicmath} 
}{}
\makeatletter
\@ifundefined{KOMAClassName}{
  \IfFileExists{parskip.sty}{%
    \usepackage{parskip}
  }{
    \setlength{\parindent}{0pt}
    \setlength{\parskip}{6pt plus 2pt minus 1pt}}
}{
  \KOMAoptions{parskip=half}}
\makeatother
\usepackage{longtable,booktabs,array}
\usepackage{caption}
\usepackage{calc} 
\usepackage{etoolbox}
\makeatletter
\patchcmd\longtable{\par}{\if@noskipsec\mbox{}\fi\par}{}{}
\makeatother
\IfFileExists{footnotehyper.sty}{\usepackage{footnotehyper}}{\usepackage{footnote}}
\makesavenoteenv{longtable}
\usepackage{graphicx}
\makeatletter
\newsavebox\pandoc@box
\newcommand*\pandocbounded[1]{
  \sbox\pandoc@box{#1}%
  \Gscale@div\@tempa{\textheight}{\dimexpr\ht\pandoc@box+\dp\pandoc@box\relax}%
  \Gscale@div\@tempb{\linewidth}{\wd\pandoc@box}%
  \ifdim\@tempb\p@<\@tempa\p@\let\@tempa\@tempb\fi
  \ifdim\@tempa\p@<\p@\scalebox{\@tempa}{\usebox\pandoc@box}%
  \else\usebox{\pandoc@box}%
  \fi%
}
\def\fps@figure{htbp}
\makeatother
\ifLuaTeX
\usepackage[bidi=basic,shorthands=off]{babel}
\else
\usepackage[bidi=default,shorthands=off]{babel}
\fi
\ifLuaTeX
  \usepackage{selnolig} 
\fi
\usepackage{bookmark}
\IfFileExists{xurl.sty}{\usepackage{xurl}}{} 
\makeatletter
\@ifundefined{xmpquote}{}{}
\makeatother
\hypersetup{
  pdftitle={Constella: Reducing the Cost of Dense Retrieval on a Frozen Index},
  pdfauthor={Dylan Couzon, Evgeniya Sukhodolskaya, and Kumar Shivendu},
  pdflang={en},
  colorlinks=true,
  linkcolor={Maroon},
  filecolor={Maroon},
  citecolor={Blue},
  urlcolor={Blue},
  pdfcreator={LaTeX via pandoc}}

\title{Constella: Reducing the Cost of Dense Retrieval on a Frozen
Index}
\author{Dylan Couzon \quad Evgeniya Sukhodolskaya \quad Kumar Shivendu\\[1ex]Qdrant\\[0.5ex]{\small\texttt{\{dylan.couzon, jenny, kumar.shivendu\}@qdrant.com}}}
\date{}

\usepackage{float,needspace}
\begin{document}
\maketitle

\subsection{Abstract}\label{abstract}

Replacing an embedding model can require re-encoding the entire corpus.
We trained two query encoders for an existing index built with Stella, a
400-million-parameter English embedding model. Constella Nano uses a
smaller transformer. Constella Zero produces dense query vectors from a
learned lookup table without running a neural network. An application
can choose among all three encoders for each request while keeping the
same index.

On a binary-quantized index of one million MS MARCO passages, Stella
took a median of 21.3 ms for query encoding and search. Zero took 1.1
ms, a 19× speedup, and retained 85\% of Stella's relevance score. Nano
took 2.5 ms, an 8.6× speedup, and retained 95\%.

In a matched test on the same workload, Zero scored 24.5\% higher than
BM25 on relevance and took 0.45 ms longer at the median. That makes a
lookup table a practical option for traffic where it meets the
application's relevance target. We show how to test that choice on an
existing index, using judged queries to determine where a cheaper
encoder is good enough and timing the full request to see what it saves.

\subsection{1. Introduction}\label{introduction}

Changing the embedding model behind an existing search index can mean
re-encoding the entire corpus. The query encoder runs on every uncached
request, so replacing that part alone could reduce a recurring cost. We
asked how much of that work a cheaper encoder could take over while the
documents and index stayed fixed.

The original query encoder served as the teacher. We ran it on example
queries and used its output vectors to train a cheaper student encoder.
Because the student learned to produce vectors in the same space, it
could search the documents already in the index. Prior work established
this form of distillation {[}3, 5{]}. We asked whether one index could
support several query encoders with different costs, and how much
retrieval quality each could preserve.

We first tested whether the replacement could still rank relevant
documents well. For each query in a separate evaluation set, we ranked
every document by cosine similarity. We compared those rankings against
relevance judgments (§2). We then measured encoding and search together.
A replacement can need a wider search over the same graph, which can
consume some of the time saved during encoding (§5).

We chose ten public English embedding models with the same tokenizer
vocabulary and used the same method to fit a lookup table for each. On
six retrieval benchmarks, the model with the highest score using its
original query encoder produced the lowest-scoring lookup table. We
chose Stella for the case study because its fitted lookup table scored
highest in that comparison.

We trained two query encoders for Stella. Nano is a distilled
transformer, and Zero builds query vectors from a learned lookup table
without running a neural network. Both Constella encoders can search the
same index as Stella (Figure 1).

\begin{figure}[H]
\centering
\includegraphics[width=1\linewidth,height=\textheight,keepaspectratio,alt={Stella encodes documents at ingestion. Stella's original query encoder, Nano's distilled transformer, and Zero's lookup table all search the same index. Zero tokenizes each query and pools the vectors it looks up. Each encoder can use its own search breadth. This setting controls how widely Qdrant explores the graph (ef in the diagram, hnsw\_ef in Qdrant).}]{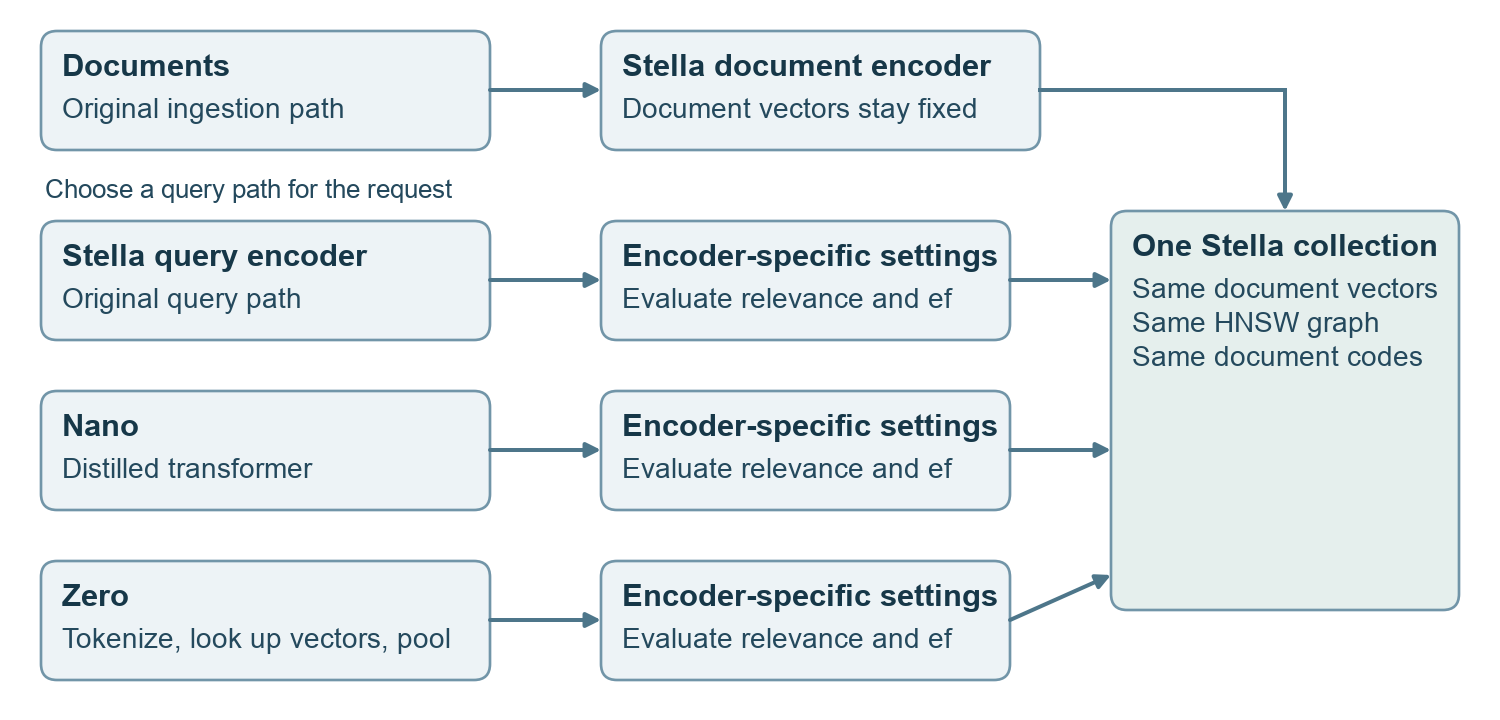}
\caption{Stella encodes documents at ingestion. Stella's original query
encoder, Nano's distilled transformer, and Zero's lookup table all
search the same index. Zero tokenizes each query and pools the vectors
it looks up. Each encoder can use its own search breadth. This setting
controls how widely Qdrant explores the graph (ef in the diagram,
hnsw\_ef in Qdrant).}
\end{figure}

\subsubsection{Prior work and scope}\label{prior-work-and-scope}

Prior studies established that a distilled query encoder can search
document vectors produced by its teacher {[}3--5{]}. Static token
representations also reduce query encoding cost {[}6{]}. pyNIFE uses
this approach to fit a lookup encoder for an existing teacher index
{[}7{]}. We applied the same fitting procedure across teachers to test
whether stronger original retrievers yield stronger replacements. We
then measured how much of the encoding speedup remained once search was
included.

Prior studies of graph search have examined how differences between
query and document distributions affect approximate retrieval {[}11,
12{]}. Our evaluation covered related English embedding models, with
fully trained replacements evaluated on Stella's index. The exploratory
graph study covered three workloads in Qdrant with a single graph
configuration.

We call a result registered when its datasets, metric and analysis were
committed to the repository before the run {[}17{]}. Some registered
tests also fixed a decision rule in advance, such as the threshold Nano
had to clear against bge-small. Results without a decision rule are
descriptive: they report a measurement but cannot confirm a claim.

\subsection{2. Which teachers yield the strongest
replacements?}\label{which-teachers-yield-the-strongest-replacements}

For an existing index, the original embedding model is already the
teacher. We compared teachers to see whether their retrieval scores
could predict how well their replacements would rank documents.

For each of the ten models in Figure 2, we fitted a lookup table and a
projection on top of a frozen transformer. We used ridge regression,
which fits the teacher's query vectors while applying a penalty to
constrain the fitted weights. Both candidates searched the original
model's existing document vectors. The registered comparison covered
lookup tables for those ten models. We also evaluated the transformer
fits in an exploratory analysis {[}1{]}.

We fitted the candidates to the original encoders' vectors for 337,981
queries. To choose the penalty strength, we compared how well each
setting ranked documents on separate judged queries from the CQADupStack
Physics and Programmers forums. We then fixed that setting and evaluated
the candidates on six other datasets using exact cosine search. We gave
each dataset equal weight. Our metric, nDCG@10, rewards placing relevant
documents higher in the top ten results {[}13{]}.

Among the ten registered models, gte-large-en-v1.5 ranked first with its
original encoder and last with its fitted lookup table. Stella produced
the highest-scoring table. Both models used 1,024-dimensional vectors.
Part of the reversal comes from a direction that all of a model's query
vectors share, as the paragraph after Figure 2 shows. We tested 16 more
models to see whether the pattern held beyond the original ten. Across
all 26, a model's original retrieval rank gave little indication of
where its lookup table would rank {[}1{]}.

\begin{figure}[H]
\centering
\includegraphics[width=1\linewidth,height=\textheight,keepaspectratio,alt={Exact nDCG@10 averaged across six datasets. The ten registered models are ordered by the retrieval score of their original encoder {[}1{]}.}]{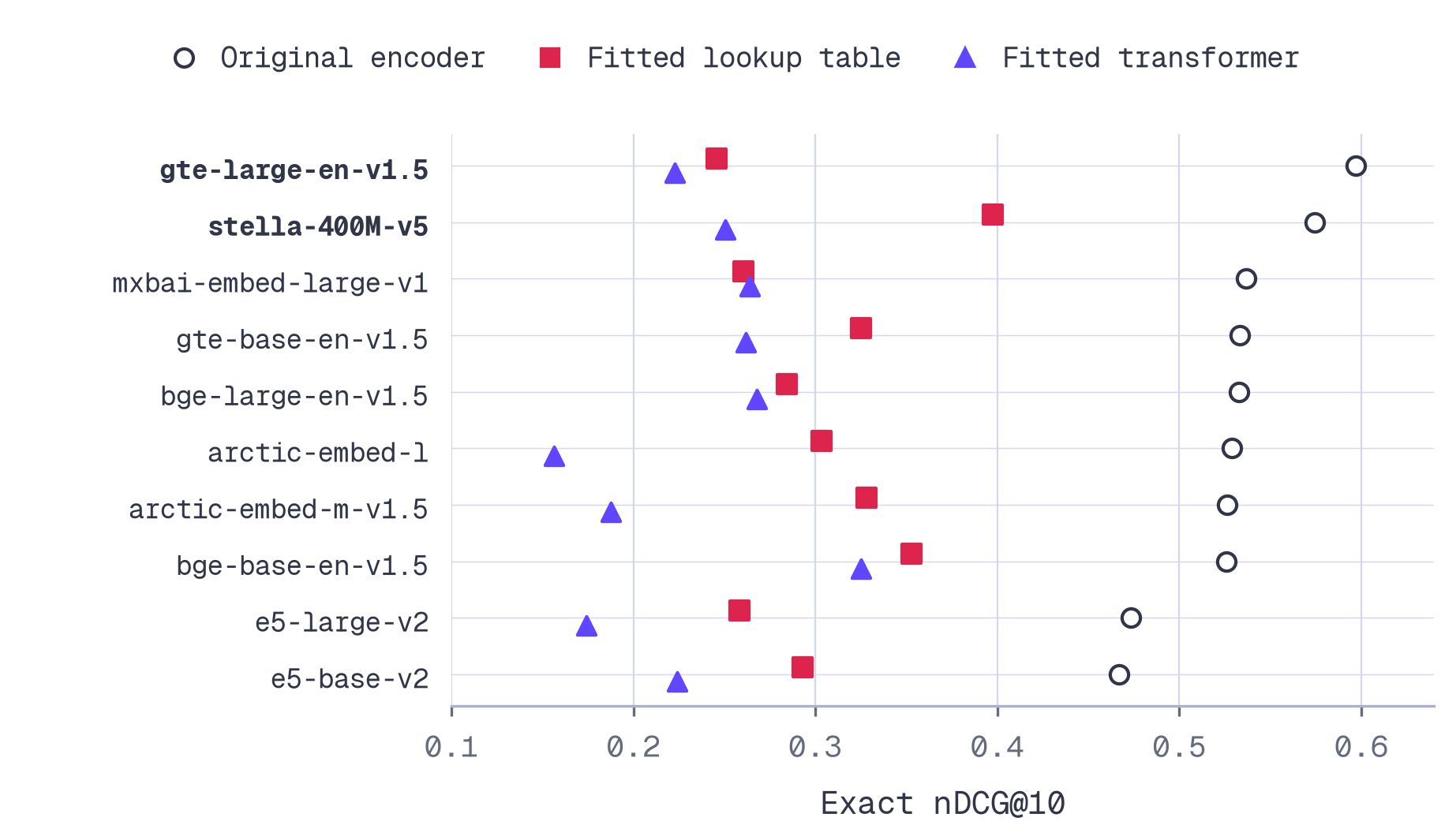}
\caption{Exact nDCG@10 averaged across six datasets. The ten registered
models are ordered by the retrieval score of their original encoder
{[}1{]}.}
\end{figure}

We also tested whether query-vector similarity could predict retrieval
quality. We measured similarity as the mean cosine similarity between
each table's query vectors and its original encoder's vectors. Both e5
tables matched their original encoders more closely than Stella's table
did, but both scored lower on retrieval. The cause is a direction that
all of an encoder's query vectors share. Embedding models often place
their vectors in a narrow cone, a property called anisotropy {[}21{]}. A
fitted table copies that shared direction but only part of what
separates one query from another, so raw similarity overstates the
match. Removing the shared direction at search time corrects much of the
loss: subtract the original encoder's mean query vector from the table's
vector, then normalize again. This step, called centering, is a standard
way to post-process embeddings {[}22{]}. In an exploratory test on four
of the six datasets, this raised 24 of the 26 fitted tables by 0.053
nDCG@10 on average, without changing the index. Stella's table still
scored highest. The released Zero table, which we trained instead of
fitting, did not improve {[}1{]}.

The table that ranked first on the development queries also ranked first
on the evaluation datasets. A predictor based on the original encoder's
retrieval score and vector dimension picked a weaker table. In a
follow-up with seven new models with completed table fits, the two
methods picked tables with the same evaluation score {[}1{]}.

For an existing index, use its original model as the teacher. If you fit
a lookup table, subtract the original model's mean query vector at
search time. Compare replacement encoders on separate queries with
relevance judgments. In our registered comparison, fitting a table took
four to seven minutes per model on an A100. That time included encoding
the training queries, except for Stella, whose vectors were already
cached {[}1{]}.

\subsubsection{How we fitted the candidate
encoders}\label{how-we-fitted-the-candidate-encoders}

\textbf{Training targets.} For each training query, we ran the original
encoder locally with its usual preprocessing and prompt. We used its
output vector as the target for both candidates. The candidates received
the query text without the original prompt.

\Needspace{9\baselineskip}
\textbf{Lookup table.} Each token had one vector. We initialized it by
running the original encoder on that token alone. All original encoders
shared the BERT WordPiece vocabulary, so the tables covered the same
tokens. The lookup encoder averages these vectors to embed a query. We
fitted the table W by minimizing the following objective.

\[\lVert XW - Y\rVert_F^2 + \lambda\lVert W - A\rVert_F^2\]

Each row of X contains a query's token counts divided by its length, so
XW gives the fitted query vectors. The subscript F denotes the Frobenius
norm. The first term sums squared errors against the teacher's vectors
Y. The second penalizes changes from the initial table A, with
\(\lambda\) controlling the penalty. This helps stabilize vectors for
rare tokens.

\textbf{Transformer projection.} We froze the bge-small backbone. Each
layer produces a 384-dimensional vector for each token. We averaged
those vectors within each layer, excluding padding. Using the final
layer alone limits the projection to 384 independent directions, even
when the output has 1,024 dimensions, as in Stella. We joined the
averages from layers 12, 8, and 4 to give the projection 1,152 inputs
and more flexibility to match the teacher's vectors. In an exploratory
test, adding each earlier layer improved retrieval on both CQADupStack
forums {[}1{]}.

We fitted a linear projection and bias by ridge regression to map these
inputs into each teacher's vector space. Both fitted encoders normalized
their output vectors before search {[}1, 15{]}.

\subsection{3. Training Nano and Zero}\label{training-nano-and-zero}

The ridge fits compared two query encoder designs across embedding
models. For Stella's index, we trained Nano and Zero separately and kept
the stored document vectors fixed.

Training a replacement requires vectors from the original encoder for
queries representative of the workload. A hosted endpoint can supply
those targets for the initial transformer fit if it reproduces the
original query vectors. If training includes passages, their targets
come from the document encoder that built the index. The transformer
projection must match the stored vector dimension. Each lookup table row
must match a token ID from the original tokenizer {[}1{]}.

\subsubsection{Training Nano}\label{training-nano}

\textbf{Initialization.} Nano is a 34.5-million-parameter query encoder
built from BAAI's bge-small-en-v1.5 {[}8, 15{]}. With the backbone
frozen, we averaged the token vectors from layers 12, 8, and 4
separately and joined the three averages. We used ridge regression to
fit a linear projection from those values into Stella's
1,024-dimensional space.

\textbf{Training objective.} We then trained the backbone and projection
jointly. For each query or passage, we minimized squared error between
Nano's normalized output and Stella's normalized vector for the same
text. Stella's vectors supplied the training targets without relevance
labels {[}1{]}.

We used three query batches for every document batch. The document
batches exposed Nano to a wider range of text while keeping most updates
focused on queries. The released checkpoint saw about 200 million
training examples, counting repeats {[}1{]}.

\textbf{Development comparison.} We kept generated queries in Nano's
training mix after a registered comparison at five million training
examples per run. The baseline used factoid questions, product queries,
claims, keywords, and titles. Adding seven generated forms and
redistributing the same training budget across all 12 raised mean
nDCG@10 from 0.4903 to 0.5024. MedicalQARetrieval accounted for 82\% of
the gain {[}1{]}.

\subsubsection{Training Zero}\label{training-zero}

\textbf{Initialization.} Zero starts with one vector per token in
Stella's WordPiece vocabulary. We initialized each row by encoding that
token with Stella, using the tokenizer's usual start and end markers.

\textbf{Training objective.} We first trained the table rows and token
weights to reproduce Stella's query vectors. We used both labeled and
unlabeled text for this step. For labeled queries, we also matched
Stella's distribution of scores across the relevant document and 31
other candidates {[}1{]}.

In the second stage, we used relevance labels to teach Zero directly
which documents should rank higher. From a pool of 338,076 labeled
query-document pairs, we trained Zero to score each judged relevant
document above alternatives sampled from a document bank and the
training data. To avoid pushing down potentially relevant results, we
excluded known relevant documents and alternatives that Stella scored
nearly as high as the labeled document or higher {[}1{]}.

\textbf{Development comparison.} At query time, Zero weights each
distinct token's vector by the square root of its count and normalizes
the sum. A token that appears four times gets twice the weight of a
single occurrence. With the int8 rows held fixed, square-root weighting
raised mean development nDCG@10 from 0.6114 to 0.6153. The comparison
was inconclusive on a second checkpoint {[}1{]}.

\subsection{4. What Nano and Zero retained on Stella's
index}\label{what-nano-and-zero-retained-on-stellas-index}

On Stella's index, the fitted lookup table outscored the frozen
transformer with a fitted projection. After full training, Nano
outscored Zero in exact search on all six datasets. The initial fits
help screen designs. The trained encoders still need their own relevance
evaluation {[}1, 17{]}.

\Needspace{12\baselineskip}
\begin{longtable}[]{@{}
  >{\raggedright\arraybackslash}p{(\linewidth - 6\tabcolsep) * \real{0.2500}}
  >{\raggedright\arraybackslash}p{(\linewidth - 6\tabcolsep) * \real{0.2500}}
  >{\raggedright\arraybackslash}p{(\linewidth - 6\tabcolsep) * \real{0.2500}}
  >{\raggedright\arraybackslash}p{(\linewidth - 6\tabcolsep) * \real{0.2500}}@{}}
\caption{Exact retrieval scores are means across 15 BEIR datasets,
weighted equally. This descriptive average includes the two CQADupStack
forums used for development. Retention is the share of Stella's score
that each replacement retained. Qdrant BM25 is the lexical baseline.
Encoding medians come from a separate CPU benchmark using 100 queries of
five to 12 words {[}2, 9{]}.}\tabularnewline
\toprule\noalign{}
\begin{minipage}[b]{\linewidth}\raggedright
\textbf{Query encoder}
\end{minipage} & \begin{minipage}[b]{\linewidth}\raggedright
\textbf{Exact nDCG@10}
\end{minipage} & \begin{minipage}[b]{\linewidth}\raggedright
\textbf{Stella score retained}
\end{minipage} & \begin{minipage}[b]{\linewidth}\raggedright
\textbf{Encoding median}
\end{minipage} \\
\midrule\noalign{}
\endfirsthead
\toprule\noalign{}
\begin{minipage}[b]{\linewidth}\raggedright
\textbf{Query encoder}
\end{minipage} & \begin{minipage}[b]{\linewidth}\raggedright
\textbf{Exact nDCG@10}
\end{minipage} & \begin{minipage}[b]{\linewidth}\raggedright
\textbf{Stella score retained}
\end{minipage} & \begin{minipage}[b]{\linewidth}\raggedright
\textbf{Encoding median}
\end{minipage} \\
\midrule\noalign{}
\endhead
\bottomrule\noalign{}
\endlastfoot
Stella & 0.5614 & Reference & 31.6 ms \\
Nano & 0.5081 & 90.5\% & 2.25 ms \\
Zero & 0.4572 & 81.4\% & 0.044 ms \\
Qdrant BM25 & 0.4006 & Lexical reference & Not timed separately \\
\end{longtable}

The relevance gap between Nano and Zero varied by dataset. Nano scored
0.238 nDCG@10 higher than Zero on TREC-COVID and 0.030 higher on Quora
{[}2{]}.

Zero's query vector depends on which tokens appear and how often they
appear. For example, ``Paris to Rome'' and ``Rome to Paris'' produce the
same vector with Zero {[}8{]}. Nano's transformer can use word order to
represent the difference. Queries whose meaning depends on word order
are therefore a useful test for a lookup encoder.

\subsection{5. Latency and relevance on a shared
index}\label{latency-and-relevance-on-a-shared-index}

Changing the query encoder changes how HNSW navigates the same graph. At
a fixed search breadth, it can miss documents that the new encoder would
rank highly in an exact search. We measured how much search each
replacement needed to stay close to its exact-search score, and what
that cost in latency.

We ran the benchmark on one million MS MARCO passages using Qdrant
1.19.1 {[}16{]} on an Apple M5 Pro. We kept every passage judged
relevant to the 6,980 development queries and sampled the rest, leaving
fewer passages to compete for the top results.

We tested both uncompressed vectors and binary quantization to see
whether cheaper candidate scoring preserved more of the encoding
savings. The binary index used one sign bit per coordinate to find
candidates and rescored them with the original vectors. All three
encoders shared an index within each format. We varied hnsw\_ef, which
controls how broadly HNSW searches the graph. For each encoder and index
format, we kept the settings that retained at least 99\% of that
encoder's own exact-search nDCG@10. Of those settings, we chose the one
with the lowest median time for encoding and search combined.

\Needspace{16\baselineskip}
\begin{longtable}[]{@{}
  >{\raggedright\arraybackslash}p{(\linewidth - 8\tabcolsep) * \real{0.2000}}
  >{\raggedright\arraybackslash}p{(\linewidth - 8\tabcolsep) * \real{0.2000}}
  >{\raggedright\arraybackslash}p{(\linewidth - 8\tabcolsep) * \real{0.2000}}
  >{\raggedright\arraybackslash}p{(\linewidth - 8\tabcolsep) * \real{0.2000}}
  >{\raggedright\arraybackslash}p{(\linewidth - 8\tabcolsep) * \real{0.2000}}@{}}
\caption{Exploratory settings from the registered sweep. Latency is the
median of per-query sums from separate encoding and search passes.
Oversampling sets the number of candidates to rescore relative to the
requested result count. Table 1 used a separate set of short queries
{[}1{]}.}\tabularnewline
\toprule\noalign{}
\begin{minipage}[b]{\linewidth}\raggedright
\textbf{Encoder and index}
\end{minipage} & \begin{minipage}[b]{\linewidth}\raggedright
\textbf{hnsw\_ef}
\end{minipage} & \begin{minipage}[b]{\linewidth}\raggedright
\textbf{Oversampling}
\end{minipage} & \begin{minipage}[b]{\linewidth}\raggedright
\textbf{nDCG@10}
\end{minipage} & \begin{minipage}[b]{\linewidth}\raggedright
\textbf{Median encoding + search}
\end{minipage} \\
\midrule\noalign{}
\endfirsthead
\toprule\noalign{}
\begin{minipage}[b]{\linewidth}\raggedright
\textbf{Encoder and index}
\end{minipage} & \begin{minipage}[b]{\linewidth}\raggedright
\textbf{hnsw\_ef}
\end{minipage} & \begin{minipage}[b]{\linewidth}\raggedright
\textbf{Oversampling}
\end{minipage} & \begin{minipage}[b]{\linewidth}\raggedright
\textbf{nDCG@10}
\end{minipage} & \begin{minipage}[b]{\linewidth}\raggedright
\textbf{Median encoding + search}
\end{minipage} \\
\midrule\noalign{}
\endhead
\bottomrule\noalign{}
\endlastfoot
Stella (binary) & 128 & 1 & 0.7226 & 21.335 ms \\
Nano (binary) & 256 & 4 & 0.6893 & 2.484 ms \\
Zero (binary) & 512 & 2 & 0.6116 & 1.113 ms \\
Stella (uncompressed) & 128 & N/A & 0.7240 & 22.229 ms \\
Nano (uncompressed) & 256 & N/A & 0.6917 & 3.847 ms \\
Zero (uncompressed) & 512 & N/A & 0.6124 & 3.613 ms \\
\end{longtable}

On this sample, Stella's binary score stayed close to its uncompressed
score with full-precision rescoring enabled. Its exact nDCG@10 was
0.7293 {[}1{]}.

Zero encoded queries in 0.026 ms at the median, compared with 1.611 ms
for Nano. With search included, Zero's lead was 0.234 ms on the
uncompressed index and 1.371 ms with binary quantization. On the
uncompressed index, Zero needed hnsw\_ef=512 to meet its relevance
target, while Nano used 256. At the same hnsw\_ef, median search times
differed by at most 7\% across encoders over the sweep of 32, 64, 128,
256, and 512 {[}1{]}.

Table 2 compares each encoder against its own exact score. At a shared
target of 0.68 nDCG@10, no tested binary setting for Zero qualified
(Figure 3). Nano met the target in 2.286 ms at hnsw\_ef=128 with
oversampling set to one {[}1{]}.

\begin{figure}[H]
\centering
\includegraphics[width=1\linewidth,height=\textheight,keepaspectratio,alt={Fastest settings at each relevance level on the million-passage sample. The arrow marks Nano's fastest binary setting that met the 0.68 nDCG@10 target {[}1{]}.}]{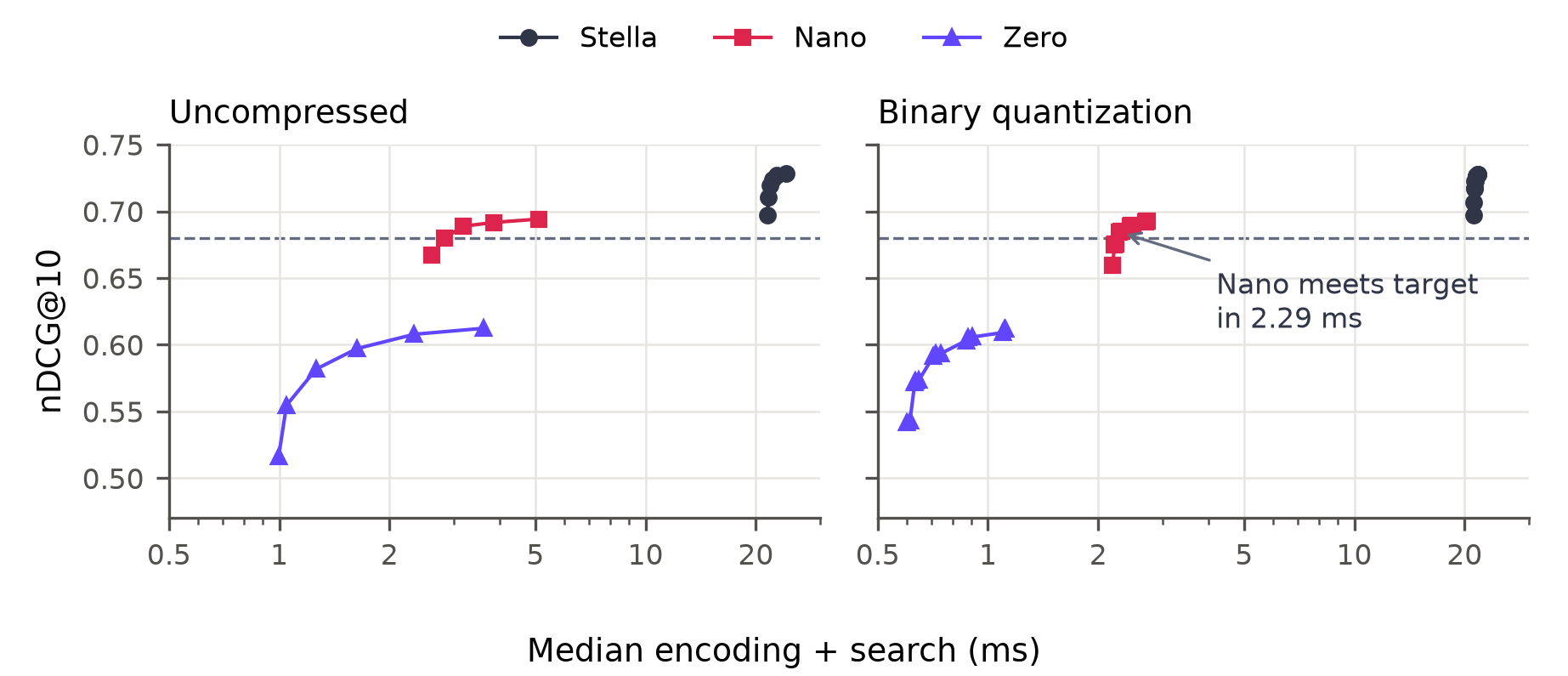}
\caption{Fastest settings at each relevance level on the million-passage
sample. The arrow marks Nano's fastest binary setting that met the 0.68
nDCG@10 target {[}1{]}.}
\end{figure}

\Needspace{12\baselineskip}
Against BM25, the lexical baseline, Zero gained 24.5\% in nDCG@10 for
0.45 ms more median latency (Table 3).

\Needspace{11\baselineskip}
\begin{longtable}[]{@{}
  >{\raggedright\arraybackslash}p{(\linewidth - 6\tabcolsep) * \real{0.2821}}
  >{\raggedright\arraybackslash}p{(\linewidth - 6\tabcolsep) * \real{0.2949}}
  >{\raggedright\arraybackslash}p{(\linewidth - 6\tabcolsep) * \real{0.2564}}
  >{\raggedright\arraybackslash}p{(\linewidth - 6\tabcolsep) * \real{0.1667}}@{}}
\caption{Separate, matched rerun against BM25 on the same one million MS
MARCO passages and 6,980 queries. Latencies are medians across three
passes timed from query text to ranked results. Zero used binary
quantization, and BM25 used a sparse index {[}19{]}.}\tabularnewline
\toprule\noalign{}
\begin{minipage}[b]{\linewidth}\raggedright
\textbf{Retrieval method}
\end{minipage} & \begin{minipage}[b]{\linewidth}\raggedright
\textbf{Median query time}
\end{minipage} & \begin{minipage}[b]{\linewidth}\raggedright
\textbf{p95 query time}
\end{minipage} & \begin{minipage}[b]{\linewidth}\raggedright
\textbf{nDCG@10}
\end{minipage} \\
\midrule\noalign{}
\endfirsthead
\toprule\noalign{}
\begin{minipage}[b]{\linewidth}\raggedright
\textbf{Retrieval method}
\end{minipage} & \begin{minipage}[b]{\linewidth}\raggedright
\textbf{Median query time}
\end{minipage} & \begin{minipage}[b]{\linewidth}\raggedright
\textbf{p95 query time}
\end{minipage} & \begin{minipage}[b]{\linewidth}\raggedright
\textbf{nDCG@10}
\end{minipage} \\
\midrule\noalign{}
\endhead
\bottomrule\noalign{}
\endlastfoot
BM25 & 0.66 ms & 0.74 ms & 0.4895 \\
Zero & 1.11 ms & 1.23 ms & 0.6094 \\
\end{longtable}

\subsubsection{Search breadth across
models}\label{search-breadth-across-models}

The latency savings depended on the workload. On the uncompressed FiQA
index, Zero saved 1.784 ms over Nano at the same 99\% retention
threshold. Nano ranked results better on both FiQA and the MS MARCO
sample {[}1{]}.

Fitted lookup tables often needed a wider search to recover their exact
neighbors. The effect on judged relevance varied by dataset. In an
exploratory comparison of 25 embedding models, each table shared an
index with its original encoder. At hnsw\_ef=64, we measured how often
the original encoders recovered documents from their own exact top ten.
On FiQA and TREC-COVID, the lookup tables needed a median hnsw\_ef of
256 to recover the same share of their own exact top ten. To match the
original encoders' relative loss in nDCG@10, all 25 tables on FiQA
needed a wider search on average or missed the target at the widest
setting. On TREC-COVID, this applied to 12 of 25 {[}1{]}.

The neighbor recovery gap also changed with index size. After we reduced
FiQA to 25,657 documents and rebuilt the index, the average gap narrowed
from 2.9 to 1.2 percentage points. The smaller sample kept all judged
relevant passages. Qdrant can use full scans on small segments, and we
did not record which segments it scanned {[}1, 16{]}.

\subsection{6. Serving and training
costs}\label{serving-and-training-costs}

\subsubsection{Serving cost}\label{serving-cost}

On Natural Questions, Nano served 605 queries per second and Zero served
653, compared with 22 for Stella on the same eight-vCPU VM. This
exploratory benchmark measured encoding and search together on one
Qdrant Edge shard with a warm page cache. At the recorded VM rate, the
measured throughput implied a cost of \$4.91 per million queries for
Stella, \$0.18 for Nano, and \$0.17 for Zero. Each encoder used its own
search settings and reached a different relevance score. Once search was
included, Nano and Zero had similar serving costs in this benchmark
{[}20{]}.

\subsubsection{Training cost}\label{training-cost}

Nano's final optimization took 57.3 hours on an A100, or about \$95 at
the recorded rate. This excludes data preparation, earlier runs, and
evaluation. With training targets prepared, we estimated that retraining
Zero would take 20 minutes. A new teacher would add an estimated eight
to 12 hours to encode the training queries. The training implementations
and released checkpoints are available in the companion repository and
model cards {[}1, 8{]}.

\subsubsection{Choosing an encoder per
request}\label{choosing-an-encoder-per-request}

A shared index lets an application reduce transformer inference by
sending some requests to Zero. A search bar, for example, could use Zero
while the user types and Stella on submission. The benchmark timed
submitted queries. The search-bar example still needs testing on partial
queries.

We used relevance judgments to estimate how much traffic could move to
Zero if we knew in advance which queries benefited most from Nano.
Across 12 BEIR-15 datasets, sending about 15\% of queries to Nano and
the rest to Zero scored 0.5163 nDCG@10, compared with 0.5161 for Nano
alone. Choosing the better of the two for every query scored 0.5473,
compared with 0.5580 for Stella. The routing rules we tested gained at
most 0.005 nDCG@10 over random assignment at the same share of Nano
requests {[}18{]}.

\subsubsection{Adding a lexical branch}\label{adding-a-lexical-branch}

Pairing Zero with BM25 enables hybrid retrieval without a neural network
at query time. Combining 100 candidates from each branch with
distribution-based score fusion raised Zero's descriptive BEIR-15 score
from 0.4572 to 0.4933 nDCG@10. This requires a sparse index and a second
search per request. The separate registered comparison used convex
fusion at a depth of 1,000 candidates {[}2, 17{]}.

\subsection{7. How retrieval quality varies across
datasets}\label{how-retrieval-quality-varies-across-datasets}

\subsubsection{Nano against compact dense
retrievers}\label{nano-against-compact-dense-retrievers}

Nano searched Stella's index. We compared it with bge-small, its
original backbone used as a standalone retriever. We also compared it
with LEAF, a compact distilled query encoder that searches its teacher's
Arctic-M index {[}5, 17{]}.

\begin{figure}[H]
\centering
\includegraphics[width=1\linewidth,height=\textheight,keepaspectratio,alt={Nano minus each baseline in nDCG@10, in registered test order. Dots show estimates and ticks show one-sided 97.5\% lower bounds from query resampling with fixed models. A bound above zero met the superiority threshold. The four-dataset group included NFCorpus, SCIDOCS, SciFact, and TREC-COVID, with no disclosed Stella training exposure. The six-dataset group added ArguAna and FiQA, both listed in Stella's training disclosure {[}14, 17{]}.}]{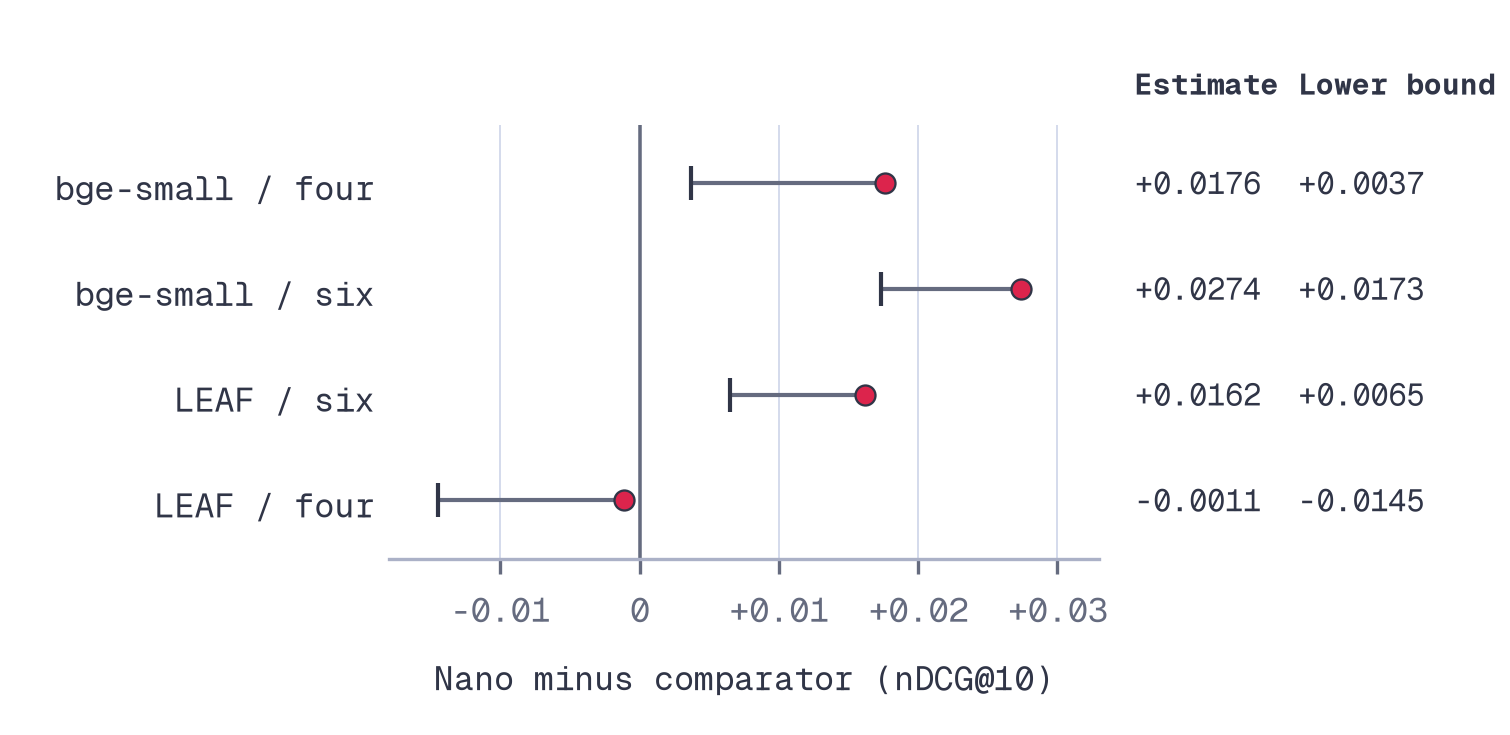}
\caption{Nano minus each baseline in nDCG@10, in registered test order.
Dots show estimates and ticks show one-sided 97.5\% lower bounds from
query resampling with fixed models. A bound above zero met the
superiority threshold. The four-dataset group included NFCorpus,
SCIDOCS, SciFact, and TREC-COVID, with no disclosed Stella training
exposure. The six-dataset group added ArguAna and FiQA, both listed in
Stella's training disclosure {[}14, 17{]}.}
\end{figure}

Nano cleared the registered superiority threshold against bge-small in
both tests (Figure 4). Its advantage over LEAF depended on which
datasets were included. The effect of prior training exposure remains
open. Both baselines scored higher on the broader BEIR-15 average {[}2,
17{]}.

On the held-out data, Nano scored close to bge-small when DBpedia-entity
and the combined CQADupStack result counted equally. LEAF led Nano with
those weights. When every query counted equally, bge-small also led
Nano. Appendix B gives the estimates and weighting details {[}17{]}.

\subsubsection{Zero compared with BM25}\label{zero-compared-with-bm25}

Zero outscored BM25 on the matched MS MARCO benchmark and on the
descriptive BEIR-15 average. Zero scored higher in the separate
registered six-dataset comparison. The result fell short of the
threshold for establishing superiority. The comparison on datasets
without disclosed Stella training exposure favored BM25. A lexical
baseline is therefore still useful when testing Zero on another workload
{[}2, 17, 19{]}.

\subsection{8. Conclusion}\label{conclusion}

A single dense index can support query encoders with very different
serving costs. On Stella's index, Nano retained more of Stella's
retrieval quality than Zero. Zero produced dense query vectors without
running a neural network. Both reduced estimated serving cost by more
than 95\% in our Natural Questions cloud benchmark {[}20{]}. On the
matched MS MARCO benchmark, Zero also scored 24.5\% higher than BM25 in
nDCG@10 {[}19{]}.

The strongest original retriever in our registered comparison produced
the weakest fitted lookup table. For teams adapting an existing index,
that result points to a practical test. Fit candidates to the original
encoder, measure relevance on representative queries, and time encoding
and search together. The same index can then serve requests at different
costs, with the original encoder still available where its relevance
gains justify the expense.

\subsection{Appendix A. Run settings}\label{appendix-a.-run-settings}

\subsubsection{Model fitting and
training}\label{model-fitting-and-training}

Stella. We used the Stella model revision linked in {[}14{]}. We stored
normalized 1,024-dimensional document vectors in fp16 and used cosine
similarity. Query encoding used fp32, the s2p\_query prompt, and a
maximum length of 512. The fitted students used no query prefix {[}1, 8,
14{]}.

Fitted candidates. We swept \(\lambda\) from \(10^{-4}\) to \(10^{-1}\)
and extended the range by one decade if selection reached an endpoint.
Tokenization included special tokens and truncated at 512 tokens. The
conjugate-gradient residual tolerance was \(10^{-6}\) in fp32 and
\(10^{-8}\) in fp64. We used attention-masked means for the transformer
features and froze bge-small at revision 5c38ec7c. The list of teachers
includes bge-small, so that fitted transformer shares its teacher's
backbone {[}1, 15{]}. An exact rerun requires recovering or
reconstructing the cleaned fitting-query list and verifying it against
the recorded hash {[}1{]}. Across the 26 models in the exploratory
lookup-table comparison, Spearman's rank correlation was +0.09 (95\%
interval \ensuremath{-}0.39 to +0.52) {[}1{]}.

Full training. Zero ran 16,000 steps of alignment and teacher-score
matching at batch 512, then 2,500 contrastive steps with 32,768 bank
negatives plus supplied negatives. We masked known positives and
candidates whose Stella score exceeded the positive document's score
minus 0.02. Nano used AdamW at batch 32 over three learning-rate cycles
from \(10^{-4}\) to \(10^{-5}\). The released model is the endpoint of
the third cycle. The companion configs pin the losses, sampling,
schedules, and source manifests {[}1{]}.

Nano initialization. We randomly sampled 60,000 queries from Nano's
training pool using seed 21. We fitted the projection on 50,000 and
chose the penalty on the remaining 10,000 by comparing vector error.
With the penalty fixed, we refitted the projection on all 60,000 queries
{[}1{]}.

Nano training data. The pool contained 3,486,034 unique queries,
including 834,462 generated from passages, and 6,070,049 eligible
document passages. Seven of the 12 query forms used generated text. We
screened and monitored training on separate judged queries from BRIGHT,
MedicalQARetrieval, LEDGER, and LegalBench {[}1{]}.

Synthetic training data. We used Qwen3-8B-AWQ revision 4da05a8e at
temperature 0.8 and top-p 0.95 with thinking disabled. Finance and
health prompts used Wikipedia passages. The other generated forms used
HotpotQA passages. The filters checked length, duplication, held-out
overlap, and spans of five or more copied words. We used Stella to
encode the accepted queries {[}1{]}.

\subsubsection{Retrieval and timing
benchmarks}\label{retrieval-and-timing-benchmarks}

BEIR-15 adds FEVER, DBpedia-entity, CQADupStack, MS MARCO, NQ, HotpotQA,
Webis-Touche2020, Quora, and Climate-FEVER to the six-dataset suite. The
descriptive BEIR-15 score weights datasets equally. CQADupStack counts
as one dataset after forum aggregation and includes both forums used for
development.

MS MARCO supplied no training targets, negatives, or generation seeds.
Nano's pretrained backbone had prior exposure. We reconstructed the
million-passage identifier list from the pinned public corpus and
development judgments using seed 20260930. Its SHA-256 hash matched the
recorded value. Binary sweeps tested oversampling of one, two, and four
{[}1, 2, 13{]}.

The encoding benchmark used 100 queries of five to 12 words, warmed
inference, batch size one, and four CPU threads on an Apple M5 Pro
{[}9{]}.

The exploratory VM benchmark used 30-second runs with batch size one and
one, two, four, or eight worker threads. We report the highest
throughput observed for each encoder at the recorded VM rate of \$0.395
per hour. Zero used the highest-scoring setting in the Natural Questions
search sweep, which retained 98.5\% of its own exact nDCG@10. Nano and
Zero saw NQ Open training questions. The benchmark used Natural
Questions test queries {[}20{]}.

With one worker, Zero completed 640 queries/s in the run with a primed
page cache and 42 queries/s in the run that started without priming
{[}20{]}.

Zero footprint. At export, we folded the learned weights into the rows
and stored them as int8 to reduce the table size. The complete 90.1 MiB
package includes the int8 rows and an fp16 reference table. The measured
loader expands the selected table to fp32, and peak process memory was
360 MiB under the encoding protocol {[}8, 9{]}.

\subsubsection{Graph search}\label{graph-search}

The exploratory comparison used FiQA, SCIDOCS, and TREC-COVID. For each
embedding model and workload, we built two indexes with different
insertion orders in Qdrant 1.19.1, using cosine similarity and HNSW with
m=16 and ef\_construct=100 {[}10{]}. We swept hnsw\_ef from 16 to 512
and computed breadth ratios per build against the original encoder at
64.

The exact-search agreement check used 200 queries per encoder with a
threshold of 0.995. The fitted tas-b transformer failed the check on
SCIDOCS, leaving 25 models. A returned document counted toward recovery
if its exact cosine score was at least the exact tenth neighbor's score
minus \(10^{-4}\). The FiQA size control retained judged positives,
sampled to 25,657 documents, and rebuilt both graphs {[}1, 16, 17{]}.

\setcounter{figure}{0}
\renewcommand{\thefigure}{B\arabic{figure}}
\subsection{Appendix B. Additional evaluation
results}\label{appendix-b.-additional-evaluation-results}

\begin{figure}[H]
\centering
\includegraphics[width=1\linewidth,height=\textheight,keepaspectratio,alt={Exact nDCG@10 for eight systems on the four held-out datasets. Stella and Zero had FEVER training exposure. Nano's training excluded FEVER {[}17{]}.}]{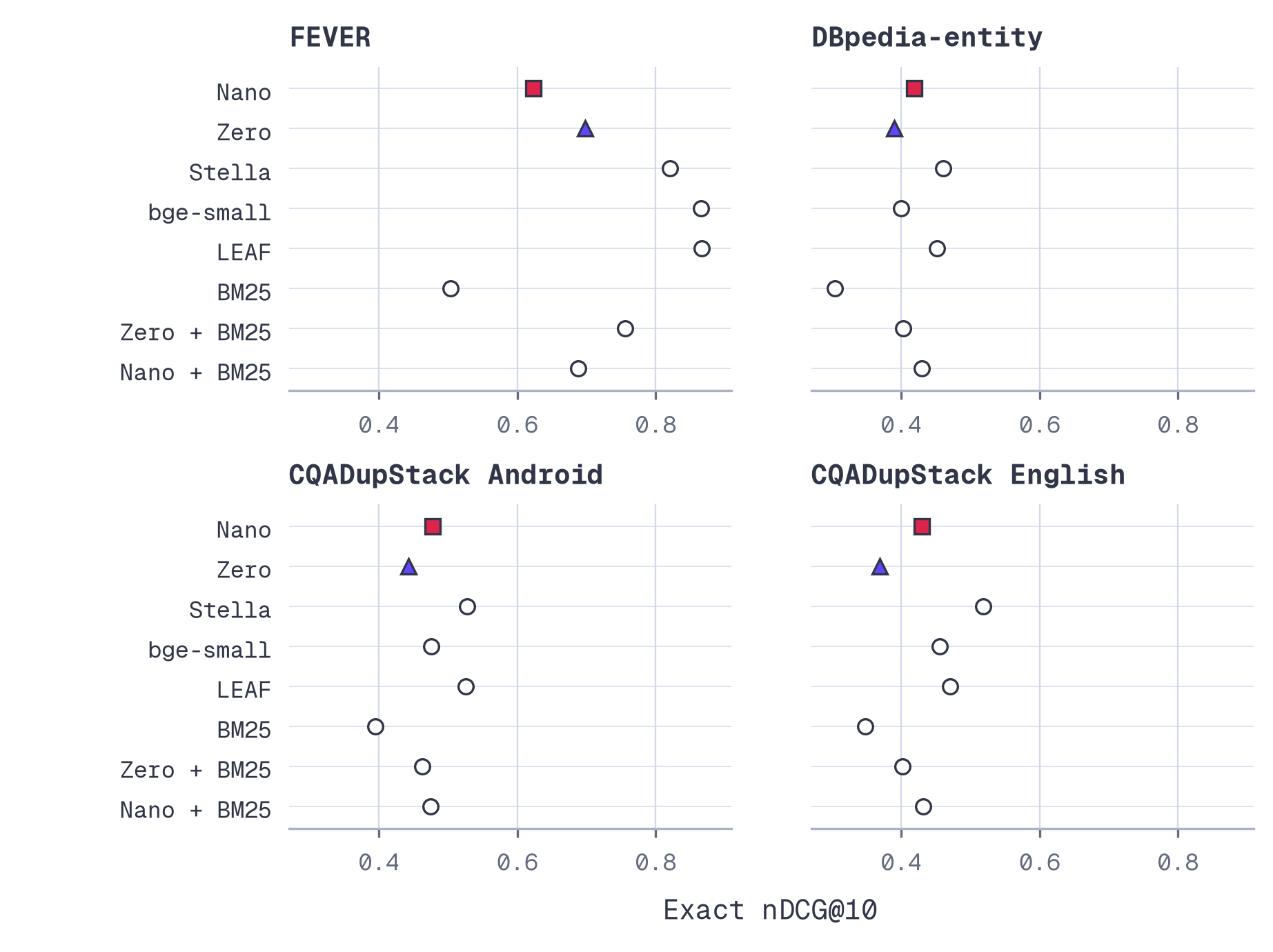}
\caption{Exact nDCG@10 for eight systems on the four held-out datasets.
Stella and Zero had FEVER training exposure. Nano's training excluded
FEVER {[}17{]}.}
\end{figure}

We evaluated eight systems once on FEVER, DBpedia-entity, and the
Android and English CQADupStack forums. The descriptive contrasts
exclude FEVER because Stella and Zero had seen it during training. We
gave half the weight to DBpedia-entity and a quarter to each forum. Nano
scored 0.0032 nDCG@10 above bge-small (95\% interval \ensuremath{-}0.0069 to +0.0134)
and 0.0389 below LEAF (\ensuremath{-}0.0488 to \ensuremath{-}0.0290). Weighting each query equally
put Nano 0.0121 below bge-small (\ensuremath{-}0.0219 to \ensuremath{-}0.0024) {[}17{]}.

Zero's registered six-dataset gain over BM25 was 0.0165 nDCG@10 (raw
95\% interval +0.0017 to +0.0311). Superiority remained unresolved
because p=0.0149 exceeded the Holm cutoff of 0.0083. In the descriptive
four-dataset comparison, BM25 led by 0.0311 (95\% interval 0.0109 to
0.0517) {[}17{]}.

On descriptive BEIR-15, Nano, bge-small, and LEAF scored 0.5081, 0.5171,
and 0.5402 nDCG@10, respectively. Zero scored 0.4572 and BM25 scored
0.4006 {[}2{]}.

\subsection{References and implementation
links}\label{references-and-implementation-links}

{[}1{]}
\href{https://github.com/Dylancouzon/asymmetric-dual-encoders/blob/540e2bb089a30c83225156945a76b1537beedcd3/m15/PAPER_EVIDENCE_MAP.md}{Companion
research snapshot, source 540e2bb0. Methods, training code, inference
paths, and evidence map.}
\href{https://github.com/Dylancouzon/asymmetric-dual-encoders/blob/540e2bb089a30c83225156945a76b1537beedcd3/m15src/e8_towers.py}{Lookup-table
implementation}.
\href{https://github.com/Dylancouzon/asymmetric-dual-encoders/blob/540e2bb089a30c83225156945a76b1537beedcd3/m15src/e19_head_screen.py}{Transformer
projection implementation}.
\href{https://github.com/Dylancouzon/asymmetric-dual-encoders/blob/540e2bb089a30c83225156945a76b1537beedcd3/m15/PAPER.md\#appendix-c-embedding-models-and-prospective-scores}{Full
model results}.
\href{https://github.com/Dylancouzon/asymmetric-dual-encoders/blob/540e2bb089a30c83225156945a76b1537beedcd3/results/m10_head_width_probe_mac.json}{Layer
comparison}.
\href{https://github.com/Dylancouzon/asymmetric-dual-encoders/blob/540e2bb089a30c83225156945a76b1537beedcd3/m7src/train.py}{Zero
training}.
\href{https://github.com/Dylancouzon/asymmetric-dual-encoders/blob/540e2bb089a30c83225156945a76b1537beedcd3/results/m15_e2_ann_msmarco1m.json}{Search
sweep}.
\href{https://github.com/Dylancouzon/asymmetric-dual-encoders/blob/540e2bb089a30c83225156945a76b1537beedcd3/m10src/nano10.py}{Nano
training}.
\href{https://github.com/Dylancouzon/asymmetric-dual-encoders/blob/540e2bb089a30c83225156945a76b1537beedcd3/m10src/forms.py}{Query
generation templates}.
\href{https://github.com/Dylancouzon/asymmetric-dual-encoders/blob/540e2bb089a30c83225156945a76b1537beedcd3/results/m10_contrast_A4-A3.json}{Nano
development comparison}.
\href{https://github.com/Dylancouzon/asymmetric-dual-encoders/blob/540e2bb089a30c83225156945a76b1537beedcd3/results/m10_exposure_table.json}{Query
form counts}.
\href{https://github.com/Dylancouzon/asymmetric-dual-encoders/blob/540e2bb089a30c83225156945a76b1537beedcd3/results/m13_build_record.json}{Nano
build record}.
\href{https://github.com/Dylancouzon/asymmetric-dual-encoders/blob/540e2bb089a30c83225156945a76b1537beedcd3/results/m7_lever4_pooling_p35w-2m-s2500.json}{Zero
pooling test}.
\href{https://github.com/Dylancouzon/asymmetric-dual-encoders/blob/540e2bb089a30c83225156945a76b1537beedcd3/results/m7_lever4_pooling_p4n-teacher16-a.json}{Zero
pooling recheck}.

{[}2{]}
\href{https://github.com/Dylancouzon/asymmetric-dual-encoders/blob/540e2bb089a30c83225156945a76b1537beedcd3/results/m20_beir15_run.json}{BEIR-15
results for all systems.}

{[}3{]} \href{https://arxiv.org/abs/2306.11550}{Yuxuan Wang and Hong
Lyu. Query Encoder Distillation via Embedding Alignment is a Strong
Baseline Method to Boost Dense Retriever Online Efficiency. Fourth
Workshop on Simple and Efficient Natural Language Processing
(SustaiNLP), pages 290--298, 2023.}

{[}4{]} \href{https://arxiv.org/abs/2301.12005}{Seungyeon Kim, Ankit
Singh Rawat, Manzil Zaheer, et al.~EmbedDistill: A Geometric Knowledge
Distillation for Information Retrieval. arXiv:2301.12005, 2023.}

{[}5{]} \href{https://arxiv.org/abs/2509.12539}{Robin Vujanic and Thomas
Rueckstiess. LEAF: Knowledge Distillation of Text Embedding Models with
Teacher-Aligned Representations. arXiv:2509.12539, 2025.}

{[}6{]} \href{https://github.com/MinishLab/model2vec}{Stephan Tulkens
and Thomas van Dongen. Model2Vec: Fast State-of-the-Art Static
Embeddings. Software, 2024. doi:10.5281/zenodo.17270888.}

{[}7{]} \href{https://github.com/stephantul/pynife}{Stéphan Tulkens.
pyNIFE: Nearly Inference Free Embeddings in Python. Software, 2025.
doi:10.5281/zenodo.17512919.}

{[}8{]} Released model artifacts.
\href{https://huggingface.co/Qdrant/constella-zero}{Constella Zero},
\href{https://huggingface.co/Qdrant/constella-nano}{Constella Nano}, and
\href{https://huggingface.co/Qdrant/stella-en-400M-v5-doc-onnx}{Stella
document encoder}.
\href{https://github.com/Dylancouzon/asymmetric-dual-encoders/blob/540e2bb089a30c83225156945a76b1537beedcd3/m11/release/zero_encoder.py}{Zero
inference implementation}.

{[}9{]}
\href{https://github.com/Dylancouzon/asymmetric-dual-encoders/blob/540e2bb089a30c83225156945a76b1537beedcd3/results/m15_e1_latency.json}{Query-encoding
timing results.}

{[}10{]} \href{https://arxiv.org/abs/1603.09320}{Yury A. Malkov and D.
A. Yashunin. Efficient and Robust Approximate Nearest Neighbor Search
Using Hierarchical Navigable Small World Graphs. IEEE Transactions on
Pattern Analysis and Machine Intelligence, 42(4):824--836, 2020.}

{[}11{]} \href{https://arxiv.org/abs/2211.12850}{Shikhar Jaiswal,
Ravishankar Krishnaswamy, Ankit Garg, Harsha Vardhan Simhadri, and
Sheshansh Agrawal. OOD-DiskANN: Efficient and Scalable Graph ANNS for
Out-of-Distribution Queries. arXiv:2211.12850, 2022.}

{[}12{]} \href{https://www.vldb.org/pvldb/vol17/p2735-chen.pdf}{Meng
Chen, Kai Zhang, Zhenying He, Yinan Jing, and X. Sean Wang. RoarGraph: A
Projected Bipartite Graph for Efficient Cross-Modal Approximate Nearest
Neighbor Search. PVLDB, 17(11):2735--2749, 2024.}

{[}13{]} Nandan Thakur, Nils Reimers, Andreas Rücklé, Abhishek
Srivastava, and Iryna Gurevych. BEIR: A Heterogenous Benchmark for
Zero-shot Evaluation of Information Retrieval Models. NeurIPS Datasets
and Benchmarks Track, 2021.
\href{https://arxiv.org/abs/2104.08663}{Paper} and
\href{https://github.com/beir-cellar/beir}{evaluation software}.

{[}14{]} Dun Zhang, Jiacheng Li, Ziyang Zeng, and Fulong Wang. Jasper
and Stella: Distillation of SOTA Embedding Models.
\href{https://arxiv.org/abs/2412.19048}{arXiv:2412.19048}, 2024.
\href{https://huggingface.co/NovaSearch/stella_en_400M_v5/tree/ffeb2b7ee715c226d4ffe5e4619f7dbb48624c20}{Stella-en-400M-v5
model card and exact revision.}

{[}15{]} Shitao Xiao, Zheng Liu, Peitian Zhang, et al.~C-Pack: Packed
Resources for General Chinese Embeddings. SIGIR, 2024.
\href{https://arxiv.org/abs/2309.07597}{arXiv:2309.07597}.
\href{https://huggingface.co/BAAI/bge-small-en-v1.5}{bge-small-en-v1.5
model card.}

{[}16{]}
\href{https://github.com/qdrant/qdrant/blob/v1.19.1/lib/segment/src/index/hnsw_index/hnsw/read_view/dispatch.rs}{Qdrant
1.19.1 search dispatch, including the unfiltered full-scan condition.}
\href{https://github.com/qdrant/qdrant/releases/tag/v1.19.1}{Qdrant
1.19.1 release notes.}

{[}17{]} Registered comparisons and held-out evaluation.
\href{https://github.com/Dylancouzon/asymmetric-dual-encoders/blob/39c9b547dc5c1aecd3aa6991eb9e9b57d54df9c9/m15/MEASUREMENTS.md}{Measurement
plan for §2 and the search experiments}.
\href{https://github.com/Dylancouzon/asymmetric-dual-encoders/blob/540e2bb089a30c83225156945a76b1537beedcd3/m15/PAPER.md\#appendix-a-registered-evaluations}{Complete
results}.
\href{https://github.com/Dylancouzon/asymmetric-dual-encoders/blob/1ee3760def23365864781df537460f30a42863d0/m10/final_run_registry.json}{Nano
registration}.
\href{https://github.com/Dylancouzon/asymmetric-dual-encoders/blob/d24c704077210f3ddd065ff7709f35a3f42ced85/m7/LEDGER.md\#statistics-pre-registered}{Zero
decision rules}.
\href{https://github.com/Dylancouzon/asymmetric-dual-encoders/blob/fe8dec22cd10b6a73fe67cbf73351c37208afb58/m20/REGISTRATION.md}{Held-out
registration}.
\href{https://github.com/Dylancouzon/asymmetric-dual-encoders/blob/540e2bb089a30c83225156945a76b1537beedcd3/m21/BENCHMARKS.md\#exact-search-retrieval-quality-dense-and-lexical-systems}{Released
encoder benchmarks}.

{[}18{]}
\href{https://github.com/Dylancouzon/asymmetric-dual-encoders/blob/540e2bb089a30c83225156945a76b1537beedcd3/results/m15_e5_oracle.json}{Routing
results, including dataset membership and the always-Stella reference.}
\href{https://github.com/Dylancouzon/asymmetric-dual-encoders/blob/540e2bb089a30c83225156945a76b1537beedcd3/results/m15_e6_router.json}{Query-text
routing results}.

{[}19{]} Matched Zero and Qdrant BM25 benchmark.
\href{https://github.com/Dylancouzon/asymmetric-dual-encoders/blob/964d3b164b037d87cd5ed816ff35890505cb5c76/results/m15_bm25_zero_msmarco1m.json}{Benchmark
results} and
\href{https://github.com/Dylancouzon/asymmetric-dual-encoders/blob/964d3b164b037d87cd5ed816ff35890505cb5c76/m15src/bm25_zero_msmarco1m.py}{benchmark
runner}.

{[}20{]} Qdrant Edge throughput on Natural Questions.
\href{https://github.com/Dylancouzon/asymmetric-dual-encoders/blob/02b49de2ae04e4012d5219782433a7d539b27103/results/m15_talk_throughput_nq_gcp-c4-standard-8-warm_e2e.json}{Warm-cache
results}.
\href{https://github.com/Dylancouzon/asymmetric-dual-encoders/blob/02b49de2ae04e4012d5219782433a7d539b27103/results/m15_talk_throughput_nq_gcp-c4-standard-8-cold_e2e.json}{Unprimed-cache
results}.
\href{https://github.com/Dylancouzon/asymmetric-dual-encoders/blob/02b49de2ae04e4012d5219782433a7d539b27103/results/m15_talk_edge_nq.json}{Natural
Questions search sweep}.
\href{https://github.com/Dylancouzon/asymmetric-dual-encoders/blob/02b49de2ae04e4012d5219782433a7d539b27103/m15/MEASUREMENTS.md\#L746-L772}{Benchmark
methods}.

{[}21{]} Kawin Ethayarajh. How Contextual are Contextualized Word
Representations? Comparing the Geometry of BERT, ELMo, and GPT-2
Embeddings. EMNLP-IJCNLP, 2019.
\href{https://arxiv.org/abs/1909.00512}{arXiv:1909.00512}

{[}22{]} Jiaqi Mu, Suma Bhat, and Pramod Viswanath. All-but-the-Top:
Simple and Effective Postprocessing for Word Representations. ICLR,
2018. \href{https://arxiv.org/abs/1702.01417}{arXiv:1702.01417}

\end{document}